\documentclass[centereq]{mems2027}

\usepackage{cite}        % numeric citations, ranges compressed
\usepackage{microtype}   % better justification in the narrow columns
\usepackage{flushend}    % equal columns on the last page (template rule)

\makeatletter
\renewcommand{\citepunct}{],\penalty\@highpenalty\ [}

\def\bstctlcite{\@ifnextchar[{\@bstctlcite}{\@bstctlcite[@auxout]}}
\def\@bstctlcite[#1]#2{\@bsphack
  \@for\@citeb:=#2\do{%
    \edef\@citeb{\expandafter\@firstofone\@citeb}%
    \if@filesw\immediate\write\csname #1\endcsname{\string\citation{\@citeb}}\fi}%
  \@esphack}
\makeatother

\graphicspath{{figures/}}

\newlength{\fitw}
\newcommand{\fittable}[3]{%
  \settowidth{\fitw}{\setlength{\tabcolsep}{0pt}\begin{tabular}{#2}#3\end{tabular}}%
  \typeout{fittable: natural width \the\fitw\space of 3.25in}%
  \setlength{\tabcolsep}{\dimexpr(3.25in-\fitw)/\numexpr2*#1\relax\relax}%
  \begin{tabular}{#2}#3\end{tabular}}
\newcommand{\hd}[2]{\begin{tabular}[c]{@{}c@{}}\textbf{#1}\\\textbf{#2}\end{tabular}}

\usepackage{xcolor}
\newif\ifmarkmine
\markminefalse
\DeclareRobustCommand{\mine}[1]{\ifmarkmine{\color{blue}#1}\else#1\fi}
\makeatletter
\newcommand{\minebib}[1]{\expandafter\def\csname minebib@#1\endcsname{}}
\let\mems@origbibitem\bibitem
\renewcommand{\bibitem}[1]{\ifmarkmine\ifcsname minebib@#1\endcsname\color{blue}\else\color{black}\fi\fi\mems@origbibitem{#1}}
\makeatother
\minebib{feldAfter60Years2008}\minebib{larsonModifiedButterworthVanDyke2000}
\minebib{varshniTemperatureDependenceElastic1970}\minebib{merzElectricOpticalBehavior1949}
\minebib{zhangDirectEvaluationDomainwall1994}
\minebib{chuQuantumAcousticsSuperconducting2017}\minebib{fichtnerAlScNIIIVSemiconductor2019}
\minebib{andersonTunableFerroelectricAcoustic2026}\minebib{andersonHighCouplingTunable2026}
\minebib{saljeElasticExcitationsBaTiO32013}
\minebib{mayrhoferCircularTestStructure2015}\minebib{tsubouchiZeroTemperatureCoefficientSAW1985}
\minebib{umedaPiezoelectricPropertiesScAlN2013}\minebib{shepardWaferFlexureTechnique1998}
\minebib{pulskampElectrodeshapingExcitationDetection2012}\minebib{chulukhadzeBimorphLithiumNiobate2026}

\title{Characterization of Barium Titanate Acoustic Resonators for Cryogenic Applications}
\author{Vivek~Tallavajhula\textsuperscript{1}, Ian~Anderson\textsuperscript{1}, Agham~\mine{B.}~Posadas\textsuperscript{2},
        Alexander~A.~Demkov\textsuperscript{1}, and Ruochen~Lu\textsuperscript{1}}
\affiliation{\textsuperscript{1}The University of Texas at Austin, USA and\\
             \textsuperscript{2}La Luce Cristallina, Inc., USA}

\begin{document}
\bstctlcite{IEEEexample:BSTcontrol}
\maketitle

\begin{abstract}
This work demonstrates the first bias-resolved characterization of barium titanate (BTO) Lamb-wave resonators from cryogenic to above-room temperature, spanning 8~K to 350~K and 0~V to 30~V. At 8~K and 30~V, the fundamental S0 mode of a released 120~nm BTO membrane reaches a Bode quality factor ($Q$) of 354 and \mine{an electromechanical coupling ($k_t^2$) of 19.1\%, giving a figure of merit} ($Q\cdot k_t^2$) of 67.6. At 8~K, \mine{DC} bias tunes the parallel resonance by 3.0\% and \mine{raises} $k_t^2$ from 6.2\% to 19.1\%. \mine{Below 125~K, coupling persists without} bias, indicating remanent polarization that may enable zero-bias transduction.
\end{abstract}

\begin{keywords}
Barium titanate, cryogenic acoustic resonators, Lamb waves, ferroelectric tuning, electromechanical coupling.
\end{keywords}

\section{Introduction}
In recent years, quantum computing has garnered significant attention as a path to computational capabilities beyond those of classical systems. Scalable superconducting \mine{quantum processors} require compact on-chip elements for manipulating quantum states. Piezoelectric acoustic resonators can couple superconducting circuits to mechanical modes for quantum memories \mine{and processing \cite{satzingerQuantumControlSurface2018,chuQuantumAcousticsSuperconducting2017,tianPiezoelectricResonatorsThinfilm2026} and for microwave-to-optical transduction \cite{shaoMicrowavetoopticalConversionUsing2019,mirhosseiniSuperconductingQubitOptical2020}.} However, most offer no frequency or coupling tunability, which is desired for in-situ control of coupling and resonant frequencies after cooldown. This limitation comes from the piezoelectric film itself (Table~\ref{tab:materials}). Aluminum nitride (AlN) and lithium niobate (LN) exhibit strong coupling and \mine{high transduction efficiency \cite{yang45GHzLithium2019,barreraThinFilmLithiumNiobate2023} and both operate at cryogenic temperatures \cite{yamamotoLowtemperatureCharacteristicsAlN2023,gruenkeSurfaceModificationCoherence2024}, yet neither can} be tuned by a small DC bias. Ferroelectric aluminum scandium nitride (AlScN) can be switched but requires large fields \cite{fichtnerAlScNIIIVSemiconductor2019,wangFilmBulkAcoustic2020}. \mine{Lead zirconate titanate (PZT) tunes at low voltage, but it contains} environmentally toxic concentrations of \mine{lead, and its high dielectric loss keeps the quality factor low at RF \cite{wangFilmBulkAcoustic2020,caiFilmBulkAcoustic2023}.}

In light of these challenges, \mine{barium titanate (BTO)} has been investigated as a platform for tunable, compact acoustic resonators at cryogenic temperatures. \mine{Like PZT, it is grown on silicon over a thin buffer layer, in this case strontium titanate (STO) \cite{posadasThickBaTiO3Epitaxial2021}.} BTO's ferroelectric polarization is set by DC bias, allowing an acoustic element to be switched and tuned without a separate varactor or MEMS switch \cite{tianPiezoelectricResonatorsThinfilm2026,andersonHighCouplingTunable2026}. DC bias aligns ferroelectric domains, activating net transduction, while the accompanying permittivity drop strengthens coupling and shifts the parallel resonance upward \cite{andersonHighCouplingTunable2026}. \mine{BTO also} enables fast, low-voltage switching, with coercive fields about two orders of magnitude below \mine{those of AlScN \cite{tianPiezoelectricResonatorsThinfilm2026}.}

\begin{table}[t]
  \centering
  \caption{Piezo/ferroelectric (FE) materials \mine{\cite{mayrhoferCircularTestStructure2015,tsubouchiZeroTemperatureCoefficientSAW1985,umedaPiezoelectricPropertiesScAlN2013,shepardWaferFlexureTechnique1998,pulskampElectrodeshapingExcitationDetection2012,chulukhadzeBimorphLithiumNiobate2026,tianPiezoelectricResonatorsThinfilm2026}}. For tunable applications, BTO offers a lead-free alternative to PZT with lower dielectric loss \mine{\cite{wangFilmBulkAcoustic2020,caiFilmBulkAcoustic2023,andersonHighCouplingTunable2026}}.}
  \label{tab:materials}
  \renewcommand{\arraystretch}{1.15}
  \fittable{7}{|c|c|c|c|c|c|c|}{%
    \hline
    \textbf{Mat.} & \mine{\hd{$d$}{(pm/V)}} & \textbf{FE} & \mine{\hd{DC}{switch}} & \textbf{Integration} & \textbf{Tuning} & \mine{\hd{Pb}{free}} \\ \hline
    AlN   & \mine{1.9--2.7} & No  & No     & \mine{Sputtered} & Low    & Yes \\ \hline
    LN    & \mine{37--40}   & Yes & No     & Bonded    & Low    & Yes \\ \hline
    AlScN & \mine{5.8--13}  & Yes & High-V & \mine{Sputtered} & \mine{1.1\%}  & Yes \\ \hline
    PZT   & \mine{59--140}  & Yes & Low-V  & Buffered  & \mine{16.6\%} & No  \\ \hline
    \textbf{BTO} & \mine{\textbf{48--58}} & \textbf{Yes} & \textbf{Low-V} & \textbf{Buffered} & \mine{\textbf{5.6\%}} & \textbf{Yes} \\ \hline
  }
\end{table}

\begin{figure}[!t]
  \centering
  \includegraphics[width=3.25in]{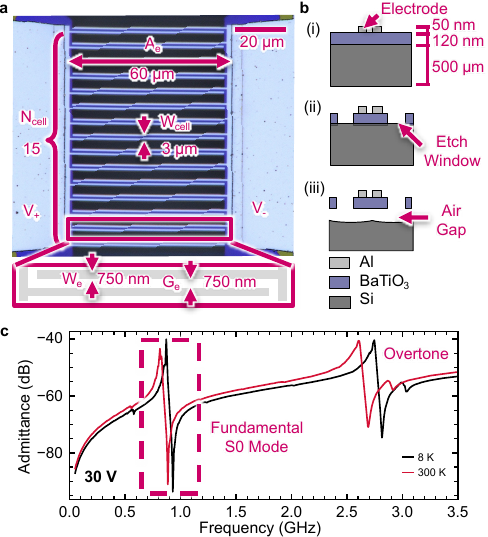}
  \caption{\mine{(a) Optical micrograph of the device.} (b) Fabrication process. (c) \mine{Measured admittance at 30~V showing the} fundamental S0 Lamb mode near 850~MHz and \mine{its third-order overtone near 2.7~GHz.}}
  \label{fig:device}
\end{figure}

\begin{figure}[t]
  \centering
  \includegraphics[width=3.25in]{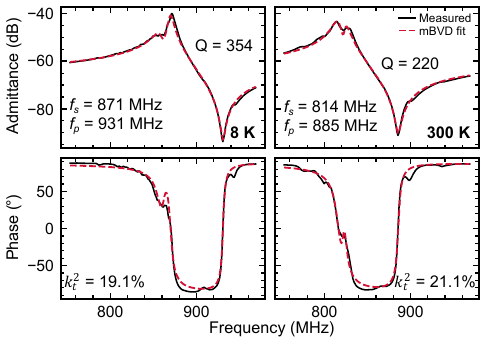}
  \caption{Measured admittance and phase (black) with two-branch mBVD fits (red) at 8 and 300~K, both at 30~V bias.}
  \label{fig:mbvd}
\end{figure}

Recent efforts have demonstrated BTO resonators at room temperature \mine{\cite{andersonTunableFerroelectricAcoustic2026}}, achieving 5.6\% \mine{tuning of the parallel resonance} with applied DC bias \cite{andersonHighCouplingTunable2026}. \mine{BTO surface acoustic wave (SAW) resonators also} retain piezoelectricity down to millikelvin temperatures \cite{tianPiezoelectricResonatorsThinfilm2026}. Before implementing acoustic resonators in cryogenic quantum systems, however, researchers require high-performance devices \mine{that survive} cooldown, as well as bias-resolved measurements \mine{that} distinguish ferroelectric evolution from acoustic loss.

In this work, we \mine{report the first bias-resolved study of} BTO Lamb-wave resonators from 8~K to 350~K, \mine{tracking resonance frequency,} Bode quality factor ($Q$), \mine{and electromechanical coupling ($k_t^2$) as the DC} bias is stepped from 0~V to 30~V. \mine{Cooling raises $Q$ while $k_t^2$ remains near 20\% at high bias, reaching a} figure of merit (FoM~$=Q\cdot k_t^2$) of 67.6 at 8~K and 30~V, \mine{which is promising for tunable acoustic elements} in cryogenic quantum processors.

\section{Design and Fabrication}
We fabricated the two-port \mine{Lamb-wave resonator from} a 120~nm BTO film \mine{on a silicon (Si)} substrate with 50~nm aluminum \mine{(Al) electrodes [Fig.~\ref{fig:device}(a)].} We define 15 parallel resonator cells of 3~$\muup$m pitch, each containing two alternating \mine{750~nm} electrodes separated by a \mine{750~nm} gap. The 3~$\muup$m cell \mine{width sets the wavelength of} the fundamental symmetric (S0) \mine{Lamb mode to} 6~$\muup$m. We observe the S0 mode at the corresponding 850~MHz resonance in Fig.~\mine{\ref{fig:device}(c), implying a velocity of about 5100~m/s, and its} third\mine{-order overtone} near 2.7~GHz. This paper focuses on the fundamental S0 mode.

Fabrication begins with molecular beam epitaxy (MBE) to grow a 5~nm STO buffer layer on \mine{the Si} substrate, upon which a 120~nm BTO film is deposited via off-axis RF magnetron sputtering \cite{posadasThickBaTiO3Epitaxial2021}. Next, we pattern the sample with electron-beam lithography (EBL) and deposit \mine{the 50~nm Al} electrodes [Fig.~\ref{fig:device}(b)(i)]. Another EBL step defines the etch windows, which we etch with Ar-ion beam milling [Fig.~\ref{fig:device}(b)(ii)], and we finally release the sample with isotropic XeF$_2$ \mine{dry etching [Fig.~\ref{fig:device}(b)(iii)].}

\section{Measurement}
The devices are measured in a Lake Shore CRX-6.5K cryogenic probe station using 150~$\muup$m pitch GGB Picoprobe \mine{ground-signal-ground} (GSG) probes and a Keysight P5028A vector network analyzer, with DC bias applied through bias tees. The stage temperature is stepped from \mine{250~K} down to 8~K \mine{and then from 275~K} up to 350~K. At each temperature, the system is calibrated with a short-open-load-thru (SOLT) standard \mine{on a CS-105 calibration substrate, and} the bias is stepped from 0~V to 30~V. \mine{At 300~K, the bias is instead stepped down from 30~V.}

\mine{We measure the two-port admittance and calculate $Q$ directly from $Y_{21}$ using the Bode method \cite{feldAfter60Years2008}, which for a reflection coefficient $\Gamma$ gives}
\begin{equation}
  Q_\mathrm{Bode}(\omega)=\omega\left|\frac{d\Gamma}{d\omega}\right|\frac{1}{1-|\Gamma|^2}
  \label{eq:bode}
\end{equation}
\mine{evaluated from 820~MHz to 920~MHz,} with the reported $Q$ being its maximum near the \mine{S0 resonance. Because this response is a closely spaced doublet,} we fit the data \mine{with} a two-branch modified Butterworth--Van Dyke (mBVD) model \mine{\cite{larsonModifiedButterworthVanDyke2000}} (Fig.~\ref{fig:mbvd}), from which we \mine{extract the} electromechanical coupling of each branch \mine{\cite{luAccurateExtractionLarge2019} as}
\begin{equation}
  k_t^2=\frac{\pi^2}{8}\cdot\frac{C_m}{C_0}
  \label{eq:kt2}
\end{equation}
where $C_m$ is the motional capacitance of the branch and $C_0$ is the \mine{shared} static capacitance. We report the combined $k_t^2$ of the two branches for our FoM \mine{calculation.}

\section{Experimental Results}
\begin{figure}[t]
  \centering
  \includegraphics[width=3.25in]{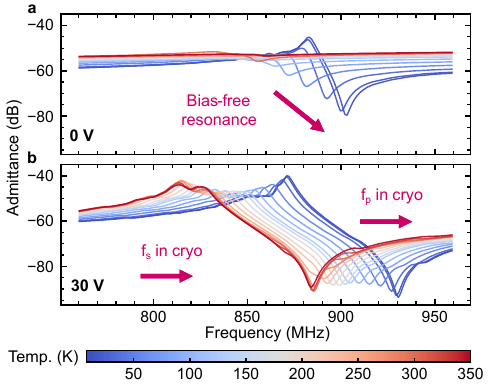}
  \caption{Admittance versus temperature at \mine{(a) 0~V and (b)} 30~V. Cooling shifts $f_s$ and $f_p$ upward, and a bias-free resonance emerges below \mine{about 125~K.}}
  \label{fig:temp}
\end{figure}

\mine{Figs.~\ref{fig:temp}(a) and (b) display the} admittance versus temperature at 0~V and 30~V, \mine{respectively.} As we cool down to cryogenic temperatures, the film becomes stiffer \mine{\cite{varshniTemperatureDependenceElastic1970}, leading to a similar} upshift in both \mine{the series} ($f_s$) and \mine{parallel} ($f_p$) \mine{resonances of 5\% to 7\% between room temperature and 8~K. The temperature coefficient of frequency} (TCF) is not constant, however. \mine{The resonance} moves only slightly \mine{above 275~K and then shifts steadily on cooling.} This is to be expected, as \mine{the tetragonal to orthorhombic transition, which occurs near 273~K in BTO films \cite{tianPiezoelectricResonatorsThinfilm2026}, is preceded by elastic softening that offsets the normal stiffening \cite{saljeElasticExcitationsBaTiO32013}.} Below 125~K, we also observe a \mine{bias-free resonance [Fig.~\ref{fig:temp}(a)] that grows stronger as the device cools. Each 0~V sweep follows a 30~V sweep at the previous temperature, so this resonance suggests that remanent polarization survives at low temperature. BTO films on the same platform show a larger coercive field and remanent polarization at cryogenic temperatures, due to reduced thermal activation of domain nucleation and wall motion \cite{tianPiezoelectricResonatorsThinfilm2026}.}

\begin{figure}[t]
  \centering
  \includegraphics[width=3.25in]{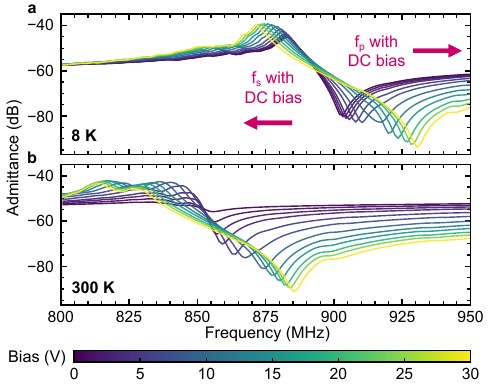}
  \caption{Admittance under 0 to 30~V DC bias at \mine{(a) 8~K and (b)} 300~K. The series and parallel features diverge as bias increases.}
  \label{fig:bias}
\end{figure}

As opposed to the translational frequency shift observed with varying temperature, \mine{$f_s$ and $f_p$ spread apart} as the applied DC bias is increased (Fig.~\ref{fig:bias}). \mine{The increasing electric field aligns the ferroelectric domains and} lowers \mine{the permittivity,} raising the effective \mine{$k_t^2$ \cite{andersonHighCouplingTunable2026}. At 8~K [Fig.~\ref{fig:bias}(a)], $f_p$ climbs by 3.0\% with bias while $f_s$ moves slightly down, and a clear resonance remains even at 0~V. At 300~K [Fig.~\ref{fig:bias}(b)], both resonances tune further, similar to} BTO resonators at room temperature \mine{\cite{andersonHighCouplingTunable2026}. Here the 0~V resonance is barely visible, even though this sweep comes down from 30~V. At room temperature, the domains return to random orientations without bias, which cancels the net coupling \cite{andersonHighCouplingTunable2026}.}

\begin{figure}[t]
  \centering
  \includegraphics[width=3.25in]{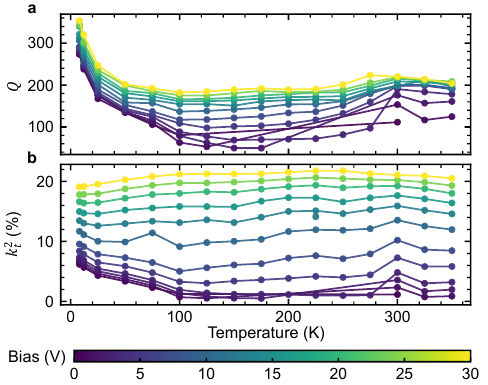}
  \caption{\mine{(a) Bode $Q$ and (b)} extracted $k_t^2$ versus temperature for DC biases from 0~V to 30~V.}
  \label{fig:vsT}
\end{figure}

\begin{figure}[t]
  \centering
  \includegraphics[width=3.25in]{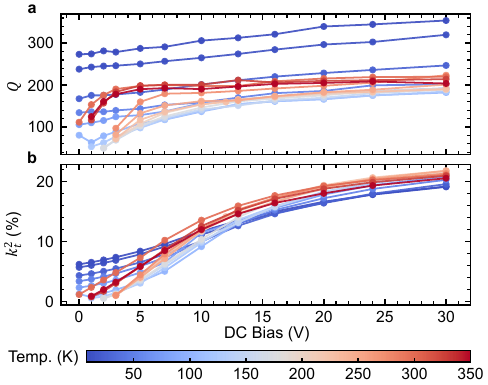}
  \caption{\mine{(a) Bode $Q$ and (b)} extracted $k_t^2$ versus DC bias for temperatures from 8~K to 350~K.}
  \label{fig:vsV}
\end{figure}

We further examine trends in quality factor and electromechanical coupling with varying temperature and bias \mine{(Figs.~\ref{fig:vsT} and \ref{fig:vsV}). At high bias, $Q$ varies little down to 50~K and then rises steeply on further cooling [Fig.~\ref{fig:vsT}(a)]. Increasing DC bias also improves $Q$ at every temperature, but $Q$ only rises above 250 after cooldown [Fig.~\ref{fig:vsV}(a)].} \mine{In contrast, $k_t^2$ depends strongly on} bias, saturating near 20\% as the bias approaches 30~V \mine{[Fig.~\ref{fig:vsV}(b)]. At high bias, it varies only weakly with temperature. Given this saturation, increasing the} bias past 30~V \mine{is unlikely to} improve the performance of our device\mine{. Below 5~V, $k_t^2$ instead falls from about 6\% at 8~K to nearly zero between 100~K and 275~K [Fig.~\ref{fig:vsT}(b)], following the bias-free resonance in Fig.~\ref{fig:temp}(a) as it fades on warming.}

\section{Discussion}
\mine{Among tunable devices in Table~\ref{tab:sota}, our FoM} of 67.6 at 8~K \mine{is the highest. It exceeds that of BTO \cite{andersonHighCouplingTunable2026}, AlScN \cite{wangFilmBulkAcoustic2020}, and PZT \cite{caiFilmBulkAcoustic2023} resonators at room temperature, and is close to cryogenic AlScN \cite{liAlScNLambWave2025} and AlN \cite{rocasPerformanceBAWResonators2013} resonators without tuning. LN reaches a higher FoM at 80~K \cite{kramerExperimentalStudyPeriodically2024} but is not tunable.} It should be noted that $Q$ definition and RF drive power differ between compared works.

\begin{table}[t]
  \centering
  \caption{\mine{Comparison with cryogenic or tunable resonators (RT: room temperature).}}
  \label{tab:sota}
  \renewcommand{\arraystretch}{1.15}
  \fittable{7}{|c|c|c|c|c|c|c|}{%
    \hline
    \textbf{Platform} & \mine{\hd{$f$}{(GHz)}} & \textbf{$Q$} & \mine{\hd{$k_t^2$}{(\%)}} & \textbf{FoM} & \textbf{Temp} & \textbf{Tunable} \\ \hline
    AlScN \mine{\cite{liAlScNLambWave2025}}                  & 0.6  & 1524 & 3.8  & 57.9 & \mine{4}~K  & No  \\ \hline
    PZT \mine{\cite{caiFilmBulkAcoustic2023}}                & 2.42 & 97.7 & 30.5 & 29.8 & RT   & Yes \\ \hline
    LN \mine{\cite{kramerExperimentalStudyPeriodically2024}} & 4.99 & 170  & 60   & 102  & 80~K & No  \\ \hline
    AlScN \mine{\cite{wangFilmBulkAcoustic2020}}             & 2.9  & \mine{213}  & 18.1 & \mine{38.6} & RT   & Yes \\ \hline
    BTO \mine{\cite{tianPiezoelectricResonatorsThinfilm2026}} & \mine{5.2} & 70   & 8    & 5.6  & RT   & Yes \\ \hline
    AlN \mine{\cite{rocasPerformanceBAWResonators2013}}      & \mine{$\sim$2.0} & 1000 & 6.5  & 65   & 40~K & No  \\ \hline
    BTO \mine{\cite{andersonHighCouplingTunable2026}}        & 0.7  & 175  & \mine{25.1} & \mine{43.9} & RT   & Yes \\ \hline
    \textbf{This work} & \textbf{0.87} & \mine{\textbf{354}} & \mine{\textbf{19.1}} & \mine{\textbf{67.6}} & \textbf{8~K} & \textbf{Yes} \\ \hline
  }
\end{table}

\mine{For cryogenic circuits, cooling moves the resonance further than the bias can tune it at 8~K. The same bias also sets the coupling, which AlN and LN resonators cannot do. Even at 0~V, the cold resonance keeps most of its $Q$ and part of its coupling (Fig.~\ref{fig:vsV}), so a device poled during cooldown could operate with no bias line.} \mine{The rise of $Q$ on cooling [Fig.~\ref{fig:vsT}(a)] suggests that temperature dependent material loss limits our devices, as seen in delay lines on the same BTO platform \cite{andersonHighCouplingTunable2026} and in thin-film LN \cite{luAcousticLossThinFilm2021}. In BTO SAW resonators, cooling suppresses losses such as phonon scattering and thermoelastic damping, which lowers the intrinsic loss by a factor of six \cite{tianPiezoelectricResonatorsThinfilm2026}. With data only} down to 8~K, \mine{we cannot yet tell which of these losses dominates. Regardless, $k_t^2$ stays near 20\% at high bias, so further gains in $Q$ raise the FoM directly. Cooling also moves the dominant peak of the doublet from the lower branch to a sharper upper branch (Fig.~\ref{fig:mbvd}). Future work will identify the origin of these branches, measure polarization loops to confirm the remanence in} cryogenic BTO \mine{films, and test the resonators at millikelvin temperatures and low power,} working towards integration into quantum computing architectures.

\section{\mine{Conclusion}}
\mine{We characterized} BTO Lamb-wave resonators from 8~K to 350~K and 0~V to 30~V. We find that cooling significantly improves quality factor, while electromechanical coupling is mostly dependent on DC bias. Our presented FoM of 67.6 at 8~K with 30~V applied DC bias \mine{is the highest among tunable resonators in Table~\ref{tab:sota}. Below 125~K, coupling persists without} bias, consistent with remanent polarization, \mine{which} may enable zero-bias transduction. \mine{Thin-film BTO on silicon} thus presents \mine{a promising tunable acoustic platform for cryogenic quantum systems.}

\section{Acknowledgements}
\mine{This work was supported by the National Science Foundation (NSF) under CAREER Award No.~2339731 and the Office of Naval Research (Grant No.~N00014-24-1-2063).}

\bibliographystyle{mems2027}
\bibliography{references}

@IEEEtranBSTCTL{IEEEexample:BSTcontrol,
  CTLuse_forced_etal = {yes},
  CTLmax_names_forced_etal = {2},
  CTLnames_show_etal = {1}
}

@article{andersonHighCouplingTunable2026,
  title = {{{High-Coupling Tunable Acoustic Resonators}} in {{Monolithic Barium Titanate}}},
  author = {Anderson, Ian and Posadas, Agham and Demkov, Alexander A. and Lu, Ruochen},
  year = 2026,
  journal = {IEEE TMTT},
  volume = {74},
  pages = {8332--8342},
  doi = {10.1109/TMTT.2026.3716563},
  urldate = {2026-11-17}
}

@article{barreraThinFilmLithiumNiobate2023,
  title = {Thin-{{Film Lithium Niobate Acoustic Filter}} at 23.5 {{GHz With}} 2.38 {{dB IL}} and 18.2\% {{FBW}}},
  author = {Barrera, Omar and Cho, Sinwoo and Matto, Lezli and Kramer, Jack and Huynh, Kenny and Chulukhadze, Vakhtang and Chang, Yen-Wei and Goorsky, Mark S. and Lu, Ruochen},
  year = 2023,
  journal = {JMEMS},
  volume = {32},
  pages = {622--625},
  issn = {1057-7157, 1941-0158},
  doi = {10.1109/JMEMS.2023.3314666},
  urldate = {2026-04-23},
  copyright = {https://ieeexplore.ieee.org/Xplorehelp/downloads/license-information/IEEE.html}
}

@article{caiFilmBulkAcoustic2023,
  title = {Film Bulk Acoustic Resonators with 400 {{MHz}} Ultrawide-Range Tunability Using Crystalline {{PZT}} Thin Film},
  author = {Cai, Xinyu and Zhang, Kaihang and Wu, Jianhui and Li, Jie and Jin, Hao and Dong, Shurong and Chen, Jinkai and Xuan, Weipeng and Luo, Jikui},
  year = 2023,
  journal = {Mater. Sci. Semicond. Process.},
  volume = {167},
  pages = {107817},
  issn = {13698001},
  doi = {10.1016/j.mssp.2023.107817},
  urldate = {2026-08-06},
  langid = {english}
}

@article{gruenkeSurfaceModificationCoherence2024,
  title = {Surface Modification and Coherence in Lithium Niobate {{SAW}} Resonators},
  author = {Gruenke, Rachel G. and Hitchcock, Oliver A. and Wollack, E. Alex and Sarabalis, Christopher J. and Jankowski, Marc and McKenna, Timothy P. and Lee, Nathan R. and {Safavi-Naeini}, Amir H.},
  year = 2024,
  journal = {Sci. Rep.},
  volume = {14},
  pages = {6663},
  issn = {2045-2322},
  doi = {10.1038/s41598-024-57168-x},
  urldate = {2026-08-07},
  langid = {english}
}

@inproceedings{kramerExperimentalStudyPeriodically2024,
  title = {Experimental {{Study}} of {{Periodically Poled Piezoelectric Film Lithium Niobate Resonator}} at {{Cryogenic Temperatures}}},
  booktitle = {Proc. {{IEEE IMS}}},
  author = {Kramer, Jack and Barrera, Omar and Cho, Sinwoo and Chulukhadze, Vakhtang and Hsu, Tzu-Hsuan and Lu, Ruochen},
  year = 2024,
  pages = {154--157},
  doi = {10.1109/IMS40175.2024.10600212},
  urldate = {2026-08-06},
  copyright = {https://doi.org/10.15223/policy-029},
  isbn = {979-8-3503-7504-6}
}

@inproceedings{liAlScNLambWave2025,
  title = {{{AlScN Lamb Wave Resonator Based}} on {{NbN Superconducting Electrode}} at {{Cryogenic Temperature}}},
  booktitle = {Proc. {{IEEE MEMS}}},
  author = {Li, Wenzhen and Xu, Xuankai and Li, Jiawei and Dong, Peng and Wang, Yiwei and Xiong, Ruihong and Li, Jun and Wu, Tao},
  year = 2025,
  pages = {585--588},
  doi = {10.1109/MEMS61431.2025.10917729},
  urldate = {2026-08-06},
  copyright = {https://doi.org/10.15223/policy-029},
  isbn = {979-8-3315-0889-0}
}

@article{luAccurateExtractionLarge2019,
  title = {Accurate {{Extraction}} of {{Large Electromechanical Coupling}} in {{Piezoelectric MEMS Resonators}}},
  author = {Lu, Ruochen and Li, Ming-Huang and Yang, Yansong and Manzaneque, Tomas and Gong, Songbin},
  year = 2019,
  journal = {JMEMS},
  volume = {28},
  pages = {209--218},
  issn = {1057-7157, 1941-0158},
  doi = {10.1109/JMEMS.2019.2892708},
  urldate = {2026-09-28},
  copyright = {https://ieeexplore.ieee.org/Xplorehelp/downloads/license-information/IEEE.html}
}

@article{luAcousticLossThinFilm2021,
  title = {Acoustic {{Loss}} in {{Thin-Film Lithium Niobate}}: {{An Experimental Study}}},
  shorttitle = {Acoustic {{Loss}} in {{Thin-Film Lithium Niobate}}},
  author = {Lu, Ruochen and Yang, Yansong and Gong, Songbin},
  year = 2021,
  journal = {JMEMS},
  volume = {30},
  pages = {632--641},
  issn = {1057-7157, 1941-0158},
  doi = {10.1109/JMEMS.2021.3092724},
  urldate = {2026-04-22},
  copyright = {https://creativecommons.org/licenses/by/4.0/legalcode}
}

@article{mirhosseiniSuperconductingQubitOptical2020,
  title = {Superconducting Qubit to Optical Photon Transduction},
  author = {Mirhosseini, Mohammad and Sipahigil, Alp and Kalaee, Mahmoud and Painter, Oskar},
  year = 2020,
  journal = {Nature},
  volume = {588},
  pages = {599--603},
  publisher = {Nature Publishing Group UK London},
  urldate = {2026-01-23},
  doi = {10.1038/s41586-020-3038-6},
}

@article{posadasThickBaTiO3Epitaxial2021,
  title = {Thick {{BaTiO}}{\textsubscript{3}} {{Epitaxial Films Integrated}} on {{Si}} by {{RF Sputtering}} for {{Electro-Optic Modulators}} in {{Si Photonics}}},
  author = {Posadas, Agham B. and Park, Hyoju and Reynaud, Marc and Cao, Wei and Reynolds, Jamie D. and Guo, Wei and Jeyaselvan, Vadivukkarasi and Beskin, Ilya and Mashanovich, Goran Z. and Warner, Jamie H. and Demkov, Alexander A.},
  year = 2021,
  journal = {ACS AMI},
  volume = {13},
  pages = {51230--51244},
  issn = {1944-8244, 1944-8252},
  doi = {10.1021/acsami.1c14048},
  urldate = {2026-11-17},
  copyright = {https://doi.org/10.15223/policy-029},
  langid = {english}
}

@inproceedings{rocasPerformanceBAWResonators2013,
  title = {Performance of {{BAW}} Resonators at Cryogenic Temperatures},
  booktitle = {Proc. {{IEEE IUS}}},
  author = {Rocas, E. and Collado, C. and Mateu, J. and Hueltes, A. and Verdu, J. and Booth, J. C. and Aigner, R.},
  year = 2013,
  pages = {1672--1675},
  doi = {10.1109/ULTSYM.2013.0426},
  urldate = {2026-08-06},
  isbn = {978-1-4673-5686-2 978-1-4673-5684-8}
}

@article{satzingerQuantumControlSurface2018,
  title = {Quantum Control of Surface Acoustic-Wave Phonons},
  author = {Satzinger, K. J. and Zhong, Y. P. and Chang, H.-S. and Peairs, G. A. and Bienfait, A. and Chou, Ming-Han and Cleland, A. Y. and Conner, C. R. and Dumur, {\'E}. and Grebel, J. and Gutierrez, I. and November, B. H. and Povey, R. G. and Whiteley, S. J. and Awschalom, D. D. and Schuster, D. I. and Cleland, A. N.},
  year = 2018,
  journal = {Nature},
  volume = {563},
  pages = {661--665},
  issn = {0028-0836, 1476-4687},
  doi = {10.1038/s41586-018-0719-5},
  urldate = {2026-08-07},
  langid = {english}
}

@article{shaoMicrowavetoopticalConversionUsing2019,
  title = {Microwave-to-Optical Conversion Using Lithium Niobate Thin-Film Acoustic Resonators},
  author = {Shao, Linbo and Yu, Mengjie and Maity, Smarak and Sinclair, Neil and Zheng, Lu and Chia, Cleaven and {Shams-Ansari}, Amirhassan and Wang, Cheng and Zhang, Mian and Lai, Keji and Lon{\v c}ar, Marko},
  year = 2019,
  journal = {Optica},
  volume = {6},
  pages = {1498--1505},
  publisher = {Optica Publishing Group},
  issn = {2334-2536},
  doi = {10.1364/OPTICA.6.001498},
  urldate = {2026-01-23},
  copyright = {\copyright{} 2019 Optical Society of America},
  langid = {english}
}

@misc{tianPiezoelectricResonatorsThinfilm2026,
  title = {Piezoelectric Resonators in Thin-Film Barium Titanate from Room Temperature to Millikelvin},
  author = {Tian, Hao and Chang, Shu-Yuan and Akhtar, Nuha and Sardashti, Kasra and Mirhosseini, Mohammad},
  year = 2026,
  howpublished = {arXiv:2606.18522},
  publisher = {arXiv},
  doi = {10.48550/ARXIV.2606.18522},
  urldate = {2026-08-06},
  copyright = {Creative Commons Attribution 4.0 International}
}

@article{wangFilmBulkAcoustic2020,
  title = {A {{Film Bulk Acoustic Resonator Based}} on {{Ferroelectric Aluminum Scandium Nitride Films}}},
  author = {Wang, Jialin and Park, Mingyo and Mertin, Stefan and Pensala, Tuomas and Ayazi, Farrokh and Ansari, Azadeh},
  year = 2020,
  journal = {JMEMS},
  volume = {29},
  pages = {741--747},
  issn = {1057-7157, 1941-0158},
  doi = {10.1109/JMEMS.2020.3014584},
  urldate = {2026-08-06},
  copyright = {https://ieeexplore.ieee.org/Xplorehelp/downloads/license-information/IEEE.html}
}

@article{yamamotoLowtemperatureCharacteristicsAlN2023,
  title = {Low-Temperature Characteristics of an {{AlN}}/{{Diamond}} Surface Acoustic Wave Resonator},
  author = {Yamamoto, Moyuki and Kurokawa, Hodaka and Fujii, Satoshi and Makino, Toshiharu and Kato, Hiromitsu and Kosaka, Hideo},
  year = 2023,
  journal = {JAP},
  volume = {134},
  pages = {215104},
  issn = {0021-8979, 1089-7550},
  doi = {10.1063/5.0165383},
  urldate = {2026-08-06},
  langid = {english}
}

@article{yang45GHzLithium2019,
  title = {4.5 {{GHz Lithium Niobate MEMS Filters With}} 10\% {{Fractional Bandwidth}} for {{5G Front-Ends}}},
  author = {Yang, Yansong and Lu, Ruochen and Gao, Liuqing and Gong, Songbin},
  year = 2019,
  journal = {JMEMS},
  volume = {28},
  pages = {575--577},
  issn = {1057-7157, 1941-0158},
  doi = {10.1109/JMEMS.2019.2922935},
  urldate = {2026-04-22},
  copyright = {https://ieeexplore.ieee.org/Xplorehelp/downloads/license-information/IEEE.html}
}

@inproceedings{feldAfter60Years2008,
  title = {After 60 Years: {{A New Formula}} for {{Computing Quality Factor Is Warranted}}},
  booktitle = {Proc. {{IEEE IUS}}},
  author = {Feld, David A. and Parker, Reed and Ruby, Richard and Bradley, Paul and Dong, Shim},
  year = 2008,
  pages = {431--436},
  doi = {10.1109/ULTSYM.2008.0105}
}

@inproceedings{larsonModifiedButterworthVanDyke2000,
  title = {Modified {{Butterworth--Van Dyke Circuit}} for {{FBAR Resonators}} and {{Automated Measurement System}}},
  booktitle = {Proc. {{IEEE IUS}}},
  author = {Larson, John D. and Bradley, Paul D. and Wartenberg, Scott and Ruby, Richard C.},
  year = 2000,
  volume = {1},
  pages = {863--868},
  doi = {10.1109/ULTSYM.2000.922679}
}

@article{varshniTemperatureDependenceElastic1970,
  title = {Temperature {{Dependence}} of the {{Elastic Constants}}},
  author = {Varshni, Y. P.},
  year = 1970,
  journal = {PRB},
  volume = {2},
  pages = {3952--3958},
  publisher = {American Physical Society},
  issn = {0556-2805},
  doi = {10.1103/PhysRevB.2.3952}
}

@article{merzElectricOpticalBehavior1949,
  title = {The {{Electric}} and {{Optical Behavior}} of {{BaTiO}}{\textsubscript{3}} {{Single-Domain Crystals}}},
  author = {Merz, Walter J.},
  year = 1949,
  journal = {Phys. Rev.},
  volume = {76},
  pages = {1221--1225},
  publisher = {American Physical Society},
  issn = {0031-899X},
  doi = {10.1103/PhysRev.76.1221}
}

@article{zhangDirectEvaluationDomainwall1994,
  title = {Direct {{Evaluation}} of {{Domain-Wall}} and {{Intrinsic Contributions}} to the {{Dielectric}} and {{Piezoelectric Response}} and {{Their Temperature Dependence}} on {{Lead Zirconate-Titanate Ceramics}}},
  author = {Zhang, Q. M. and Wang, H. and Kim, N. and Cross, L. E.},
  year = 1994,
  journal = {JAP},
  volume = {75},
  pages = {454--459},
  publisher = {AIP Publishing},
  issn = {0021-8979},
  doi = {10.1063/1.355874}
}

@article{chuQuantumAcousticsSuperconducting2017,
  title = {Quantum Acoustics with Superconducting Qubits},
  author = {Chu, Yiwen and Kharel, Prashanta and Renninger, William H. and Burkhart, Luke D. and Frunzio, Luigi and Rakich, Peter T. and Schoelkopf, Robert J.},
  year = 2017,
  journal = {Science},
  volume = {358},
  pages = {199--202},
  doi = {10.1126/science.aao1511}
}

@article{fichtnerAlScNIIIVSemiconductor2019,
  title = {{{AlScN}}: {{A III-V Semiconductor Based Ferroelectric}}},
  author = {Fichtner, Simon and Wolff, Niklas and Lofink, Fabian and Kienle, Lorenz and Wagner, Bernhard},
  year = 2019,
  journal = {JAP},
  volume = {125},
  pages = {114103},
  doi = {10.1063/1.5084945}
}

@article{saljeElasticExcitationsBaTiO32013,
  title = {Elastic {{Excitations}} in {{BaTiO}}{\textsubscript{3}} {{Single Crystals}} and {{Ceramics}}: {{Mobile Domain Boundaries}} and {{Polar Nanoregions Observed}} by {{Resonant Ultrasonic Spectroscopy}}},
  author = {Salje, Ekhard K. H. and Carpenter, Michael A. and Nataf, Guillaume F. and Picht, Gunnar and Webber, Kyle and Weerasinghe, Jeevaka and Lisenkov, S. and Bellaiche, L.},
  year = 2013,
  journal = {PRB},
  volume = {87},
  pages = {014106},
  doi = {10.1103/PhysRevB.87.014106}
}

@inproceedings{andersonTunableFerroelectricAcoustic2026,
  title = {Tunable {{Ferroelectric Acoustic Resonators}} in {{Monolithic Thin-Film Barium Titanate}}},
  booktitle = {Proc. {{IEEE IC-MAM}}},
  author = {Anderson, Ian and Posadas, Agham and Demkov, Alexander A. and Lu, Ruochen},
  year = 2026,
  pages = {61--64},
  doi = {10.1109/IC-MAM68320.2026.11593518}
}

@article{mayrhoferCircularTestStructure2015,
  title = {Circular {{Test Structure}} for the {{Determination}} of {{Piezoelectric Constants}} of {{Sc}}\textsubscript{x}{{Al}}\textsubscript{1-x}{{N Thin Films Applying Laser Doppler Vibrometry}} and {{FEM Simulations}}},
  author = {Mayrhofer, P. M. and Euchner, H. and Bittner, A. and Schmid, U.},
  year = 2015,
  journal = {Sens. Actuators A},
  volume = {222},
  pages = {301--308},
  doi = {10.1016/j.sna.2014.10.024}
}

@article{tsubouchiZeroTemperatureCoefficientSAW1985,
  title = {Zero-{{Temperature-Coefficient SAW Devices}} on {{AlN Epitaxial Films}}},
  author = {Tsubouchi, K. and Mikoshiba, N.},
  year = 1985,
  journal = {IEEE Trans. Sonics Ultrason.},
  volume = {32},
  pages = {634--644},
  doi = {10.1109/T-SU.1985.31647}
}

@inproceedings{umedaPiezoelectricPropertiesScAlN2013,
  title = {Piezoelectric {{Properties}} of {{ScAlN Thin Films}} for {{Piezo-MEMS Devices}}},
  booktitle = {Proc. {{IEEE MEMS}}},
  author = {Umeda, Keiichi and Kawai, H. and Honda, A. and Akiyama, M. and Kato, T. and Fukura, T.},
  year = 2013,
  pages = {733--736},
  doi = {10.1109/MEMSYS.2013.6474347}
}

@article{shepardWaferFlexureTechnique1998,
  title = {The {{Wafer Flexure Technique}} for the {{Determination}} of the {{Transverse Piezoelectric Coefficient}} ({d}\textsubscript{31}) of {{PZT Thin Films}}},
  author = {Shepard, J. F. and Moses, P. J. and Trolier-McKinstry, S.},
  year = 1998,
  journal = {Sens. Actuators A},
  volume = {71},
  pages = {133--138},
  doi = {10.1016/S0924-4247(98)00161-7}
}

@article{pulskampElectrodeshapingExcitationDetection2012,
  title = {Electrode-{{Shaping}} for the {{Excitation}} and {{Detection}} of {{Permitted Arbitrary Modes}} in {{Arbitrary Geometries}} in {{Piezoelectric Resonators}}},
  author = {Pulskamp, Jeffrey S. and Bedair, Sarah S. and Polcawich, Ronald G. and Smith, Gabriel L. and Martin, Joel and Power, Brian and Bhave, Sunil A.},
  year = 2012,
  journal = {IEEE TUFFC},
  volume = {59},
  pages = {1043--1060},
  doi = {10.1109/TUFFC.2012.2290}
}

@article{chulukhadzeBimorphLithiumNiobate2026,
  title = {Bimorph {{Lithium Niobate Piezoelectric Micromachined Ultrasonic Transducers}}},
  author = {Chulukhadze, Vakhtang and Liu, Zihuan and Yao, Ziqian and Matto, Lezli and Hsu, Tzu-Hsuan and Ravi, Nishanth and Niu, Xiaoyu and Liao, Michael E. and Goorsky, Mark S. and Hall, Neal and Lu, Ruochen},
  year = 2026,
  journal = {IEEE Trans. Ultrason.},
  volume = {73},
  pages = {574--585},
  doi = {10.1109/TUSON.2026.3680394}
}

\section{Contact}
\mine{*V. Tallavajhula, vivek.tallav@utexas.edu}

\end{document}